\documentclass[12pt]{article}
\usepackage[letterpaper,margin=2.5cm]{geometry}
\usepackage[T1]{fontenc}
\usepackage{mathptmx}
\usepackage{amsmath,amssymb,bm}
\usepackage{graphicx}
\usepackage{xcolor}
\usepackage{booktabs,array}
\usepackage[super,sort&compress,comma]{natbib}
\usepackage{url}
\usepackage[hidelinks,pdftitle={A periodic table of waves trapped in open structures},pdfauthor={Alex Krasnok}]{hyperref}
\usepackage{float}
\usepackage{caption}
\DeclareCaptionLabelSeparator{nbar}{ | }

\usepackage{setspace}
\usepackage{needspace}
\usepackage{titlesec}
\titleformat{\section}{\normalfont\bfseries}{}{0pt}{}
\titlespacing*{\section}{0pt}{12pt}{2pt}
\newcommand{\Rl}{R$\ell$}
\newcommand{\gw}{\gamma/\omega}
\newcommand{\pnl}[1]{\textbf{#1},}
\newcommand{\mhead}[1]{\par\medskip\noindent\textbf{#1}\par\nopagebreak}

\begin{document}

\begin{center}
{\Large\bfseries A periodic table of waves trapped in open structures\par}
\vspace{12pt}
{\large Alex Krasnok$^{\ast}$\par}
\vspace{4pt}
{Department of Electrical and Computer Engineering, Florida International University,\\ Miami, FL 33174, USA\par}
\vspace{2pt}
{$^\ast$e-mail: akrasnok@fiu.edu\par}
\end{center}

\begin{doublespace}
\noindent\textbf{Waves usually escape from a structure open to its surroundings, yet some stay trapped although waves of the same frequency could carry their energy away. Such bound states in the continuum, predicted for electrons in 1929\citep{vonNeumann1929}, have been found for water waves, sound, and light\citep{Ursell1951,Parker1966,Hsu2013}. They give the sharpest resonances an open structure can have and serve in lasers and biosensors\citep{Kodigala2017,Tittl2018,Yesilkoy2019}. No rule says which kinds exist or how much tuning each needs. Here we show that three whole numbers, set by the symmetry of a structure and by the escape routes open at its frequency, fix how many conditions a trapped wave has to meet. This count sorts the trapped states of any wave into a periodic table, with rows for the kind of symmetry and columns for the number of parameters to tune. Experiments have reached only two of its ten simplest places, and calculations five more. The table predicts a structure for each of the eight places without an experimental example, three of them empty until now. Calculations find all eight where the table places them, full-wave simulations for seven and a model of a resonator modulated in time for the eighth, and a second, independent calculation checks each. They include the first trapped states of light made of Kramers pairs, waves that time reversal and a spatial symmetry lock into pairs, and a microwave cavity that keeps such a pair dark although its walls absorb. The table gives a designer the symmetry and the tuning that a chosen kind of trapped wave needs.}

\vspace{6pt}
A wave inside an open structure usually escapes, because the surroundings can carry waves of its frequency away. Some waves stay anyway. The physicist Paul Ehrenfest showed in 1910 that a charge distribution can move periodically without radiating\citep{Ehrenfest1910}. In 1929 von Neumann and Wigner constructed a potential that holds an electron at an energy at which the electron could move freely\citep{vonNeumann1929}. Such states are called bound states in the continuum (BICs)\citep{StillingerHerrick1975}, where the continuum is the range of frequencies at which waves can travel away. BICs trap water waves near obstacles\citep{Ursell1951}, sound in ducts\citep{Parker1966,Evans1994}, and light in gratings\citep{Marinica2008}, arrays of waveguides\citep{Plotnik2011}, and photonic crystal slabs, thin films patterned with a periodic lattice of holes\citep{Hsu2013}.

The sharpness of a resonance is measured by its quality factor $Q=\omega/2\gamma$, where $\omega$ is the angular frequency and $\gamma$ the rate at which the amplitude decays. A BIC loses nothing to its surroundings, so it gives the narrowest resonance an open structure can have. BICs and the slightly leaky modes next to them, called quasi-BICs, serve in lasers\citep{Kodigala2017,Ha2018}, frequency converters\citep{Carletti2018}, sources of circularly polarized light\citep{ChenY2023}, and sensors for biology and medicine that detect molecules without labels through the shift of a sharp resonance\citep{Tittl2018,Yesilkoy2019}. In each of these uses the kind of BIC decides how well a device tolerates errors of fabrication. Some BICs survive any change of the structure that keeps a symmetry, some return when one parameter is retuned, and others need several parameters tuned together.

A mode can be dark for three reasons. Its symmetry can differ from that of every outgoing wave\citep{Fan2002,Lee2012}, two resonances can cancel each other's radiation\citep{Friedrich1985}, or a parameter can be tuned until the remaining radiation vanishes\citep{Hsu2013}. Reviews sort BICs by these mechanisms\citep{Hsu2016,Koshelev2019,Sadreev2021,Kang2023}. In a photonic crystal slab, time reversal combined with a half turn makes real the radiated amplitudes of the two polarizations of light, the two independent directions of its electric field, so that a BIC needs two conditions\citep{Zhen2014}. Such a BIC carries an integer topological charge, the number of turns that the polarization of the emitted light makes around it. Later work counted the conditions for gratings with several outgoing waves\citep{Bykov2024} and for single modes\citep{Yuan2020,Yuan2021,Abdrabou2023}, mapped BICs in slabs\citep{Liu2026}, and counted the conditions for scattering without reflection\citep{Sweeney2020,Stone2020}. These counts treat one mode at a time. Modes that share one frequency, called degenerate, are common in structures with rotation axes. Symmetry analyses give selection rules for them\citep{Overvig2020,Gladyshev2020} but not the number of conditions they need, and the same holds for pairs of resonances that a symmetry ties together. No classification marks the kinds of BICs that remain to be found.

\begin{figure}[H]
\centering
\includegraphics[width=\textwidth,height=0.62\textheight,keepaspectratio]{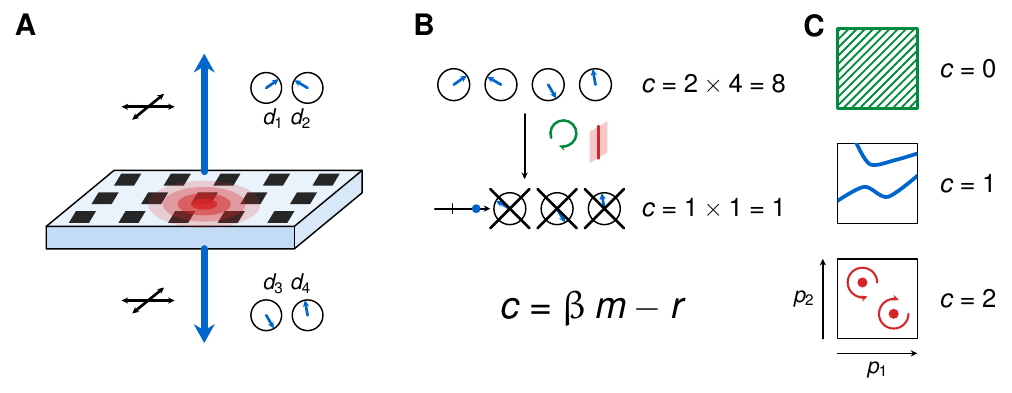}
\caption{\textbf{Symmetry sets the number of conditions for a trapped wave.} \pnl{a} A mode of a patterned slab leaks into the open radiation channels, here the waves emitted up and down in two polarizations, and stays trapped only if it cancels each leak in amplitude and phase. \pnl{b} Without symmetry the four channels impose $c=2\times4=8$ real conditions. Symmetry closes the channels of other sectors and can make the remaining couplings real, which leaves $c=\beta m-r$ conditions, here $c=1$. Here $m$ counts the independent couplings of the mode, $\beta$ the real components of each coupling (1, 2, or 4), and $r$ the conditions that a degeneracy meets by itself. \pnl{c} In a plane of two parameters $p_1$ and $p_2$, the trapped states of a mode fill the plane when $c=0$, lie on curves when $c=1$, and sit at isolated points when $c=2$.}
\end{figure}

Here we show that the number $c$ of real conditions that a BIC must meet follows from three integers (equation~(1) and Fig.~1). These integers come from the symmetry of a structure and from the outgoing waves open at its frequency. The number $c$ decides whether BICs fill whole families of structures, lie on lines, or occur at isolated points. The first integer, $\beta$, is the index of Dyson's threefold way, which sorts symmetries into three classes\citep{Dyson1962,Beenakker1997}. Here it records whether the radiated amplitudes of a mode are real numbers, complex numbers, or quaternions, numbers with four real components. The last case arises for Kramers pairs, pairs of resonances that an operation including time reversal ties together, as time reversal ties the two spin states of an electron. The second integer, $m$, counts the independent couplings to the open outgoing waves, and the third, $r$, counts the conditions that a degeneracy meets by itself. The count places the BICs of every kind of wave in one periodic table. A column groups BICs that need the same number of conditions, as a column of the chemical table groups atoms of one valence. Experiments have reached only two of the ten simplest elements. Calculations have reached five more, and the last three had no known BIC. For each of the eight elements without an experimental example the table predicts a structure and the shape of its set of BICs. Our calculations find these BICs with the dimension and the growth of the width that equation~(1) predicts. For seven elements they are full-wave simulations, which solve the complete wave equations, and for Rv they solve the equations of a resonator whose frequency is modulated in time. A second, independent calculation checks each element, as Supplementary Table~2 lists with what each check confirms. Among them are the first BICs of light formed by Kramers pairs and a microwave cavity that keeps a Kramers pair dark at every value of its parameters.

\needspace{6\baselineskip}\section{Counting the conditions for trapping}

A noise-canceling headphone silences sound that reaches the ear along one path by adding a wave of equal amplitude and opposite phase, so it needs two settings for each path. A trapped wave faces the same task. A mode of an open structure leaks into the outgoing waves available at its frequency, called radiation channels. It stays trapped only if its amplitude vanishes in every channel (Fig.~1a). For a slab patterned periodically in its plane, the channels are the diffraction orders, the directions into which the slab scatters a plane wave, a wave with flat fronts. For a resonator attached to waveguides, called leads, they are the waves that the leads guide. The decay rate of the mode is proportional to the sum of the squared magnitudes of its couplings to the open channels\citep{Fan2003,Suh2004}. Each coupling is a complex number, with an amplitude and a phase, so without symmetry $M$ open channels impose $2M$ real conditions.

Symmetry lowers this count in three ways, each measured by an integer (Fig.~1b, Methods and Supplementary Section~1). First, the rotations and reflections that leave the structure unchanged sort its modes and channels into classes called symmetry sectors. A mode couples only to channels of its own sector, and $m$ counts its independent couplings there. Second, time reversal, which runs a wave backward in time, alone or combined with a rotation or a reflection, can make every coupling real, $\beta=1$. Without such a symmetry, or when it exchanges two degenerate modes, the couplings are complex, $\beta=2$. When the combined operation applied twice reverses the sign of the wave, every mode has a partner with the same frequency and decay rate. Such a Kramers pair resembles the two spin states of an electron, which time reversal ties together in the same way. Its couplings to a pair of channels have four real components, $\beta=4$ \citep{Herring1937,Bradley1972}. Third, degenerate modes can be combined freely, and a suitable combination meets $r$ of the conditions by itself. The number of conditions is then
\begin{equation}
c=\beta m-r,\qquad \dim\{\mathrm{BIC}\}=D-c,
\end{equation}
where $D$ is the number of real parameters varied, such as the size of the holes, the thickness of a slab, or the angle of incidence. A degeneracy forced by symmetry persists at every value of the parameters, whereas an accidental one costs $\beta+1$ conditions, as von Neumann and Wigner found for two crossing levels\citep{vonNeumann1929b}.

With $c=0$ the BIC is protected and exists at every value of the parameters while the set of open channels stays the same. If $c=D-1$, BICs lie on curves, and if $c=D$, they are isolated points (Fig.~1c). A point BIC is generic when the $c$ conditions change independently with the $D$ parameters. The decay rate $\gamma$, which sets the width of the resonance line, then grows as the square of the distance from the BIC in every direction. We test this growth at each isolated BIC reported below. An isolated BIC with $c=2$ carries an integer charge, the number of turns of the phase of its coupling around it\citep{Zhen2014}. For $c>2$ the charge becomes the degree of the map from the parameters to the conditions (Methods). It counts, with sign, how often the couplings wind around zero as the parameters circle the BIC. The real and quaternionic rows rest on time reversal, which absorption and gain break. Reciprocity, the symmetry of the response under exchange of source and detector, can take its place, as in the cavity below. Otherwise these rows apply where absorption is weak on the scale of the widths considered.

\needspace{6\baselineskip}\section{A periodic table of trapped waves}

The pair $(\beta,c)$ of a mode in a given family of parameters is its element (Fig.~2). The BICs of one element need the same number of conditions for any wave and any structure, so in families of equal size they form sets of the same dimension. The symbol of an element joins the class of the couplings, R (real), C (complex), or Q (quaternionic), with a letter for $c$. This letter stands for protected BICs (p, $c=0$), lines ($\ell$, $c=1$), vortices (v, $c=2$), or points that need three (m) or four (q) parameters. A degeneracy removes conditions in multiples of $\beta$, so the complex row has only even columns and the quaternionic row only multiples of four. Different triples $(m,\beta,r)$ that give the same element are isotopes, by analogy with atoms of one element that differ in their nuclei. A ring resonator with two leads, $(2,1,1)$, keeps one condition after its two degenerate modes couple to the leads. So does a single mode with one channel, $(1,1,0)$, and both are \Rl. A family with $D$ parameters reaches only the columns $c\le D$, so two parameters reach six elements, and four reach all ten.

\begin{figure}[H]
\centering
\includegraphics[width=\textwidth,height=0.62\textheight,keepaspectratio]{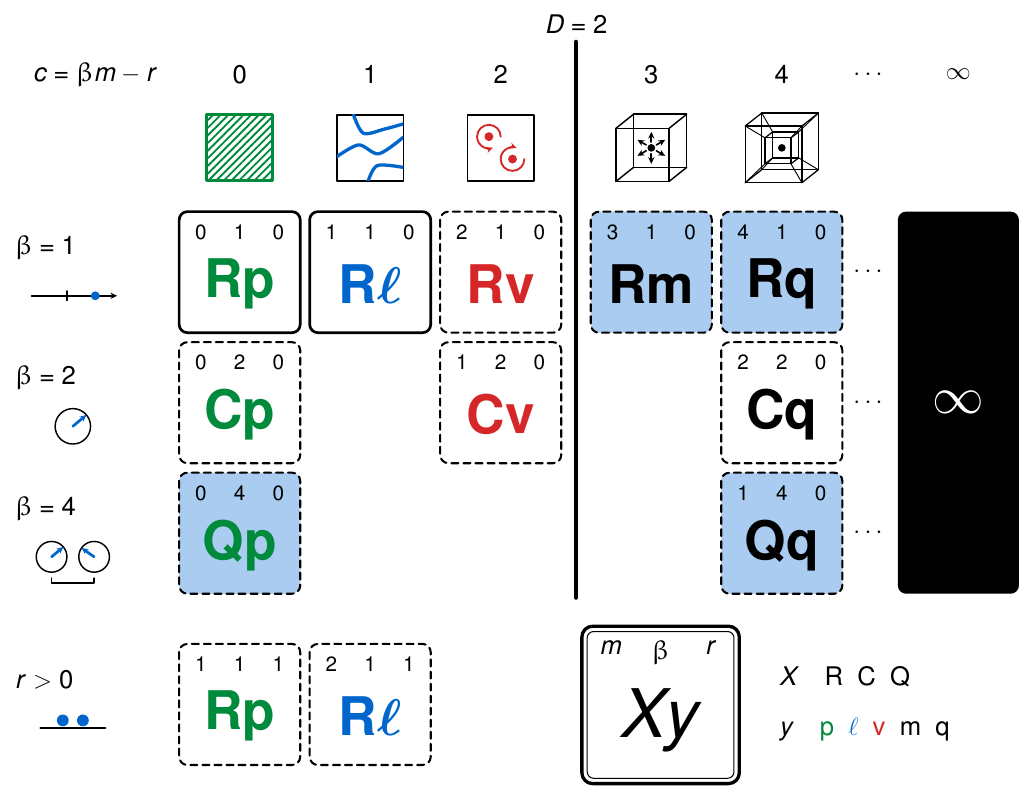}
\caption{\textbf{Periodic table of bound states in the continuum.} Each tile is an element $(\beta,c)$, where $c=\beta m-r$ is the number of real conditions that its bound states in the continuum (BICs) must meet. The integers on a tile give the simplest triple $(m,\beta,r)$ that realizes it, where $m$ is the number of independent couplings that symmetry allows to the open channels, $\beta$ is the number of real components of each coupling, and $r$ is the number of conditions that a degeneracy meets by itself. The first letter of a symbol names the row (R real, C complex, Q quaternionic). The second, drawn as an icon at top, names the set of BICs, which is the whole parameter plane (p), lines ($\ell$), points around which the coupling winds (v), or points that need three or four parameters (m, q). The vertical line marks the limit $c\le D$ for $D=2$ parameters. The black column ($c=\infty$) contains compact bodies of ordinary materials, which radiate into infinitely many channels and therefore have no BICs. The bottom row shows isotopes, triples with degenerate modes ($r>0$) that give the same element. Solid frames mark elements observed in experiments, dashed frames mark elements without an observed example, and tinted tiles mark elements whose first full-wave example is given here.}
\end{figure}

The three integers follow from the structure and the frequency, so a mode can be placed in the table before any calculation (Supplementary Section~2). The type of wave enters only through the channels. Light carries two polarizations, sound one pressure, and an elastic solid three displacements, so one structure can belong to different elements for different waves (Supplementary Table~1). Consider a slab with a square lattice of square holes (Fig.~3a). Take waves that travel perpendicular to the slab, called normal incidence, at frequencies below the first diffraction threshold, where the slab begins to scatter waves at an angle. The only channels are then the waves emitted straight up and down. For light their two polarizations couple to the degenerate pairs of modes of the slab. Mirror planes keep the couplings real, and the up-down mirror leaves one channel in each sector, so $\beta=1$, $m=1$, and $c=1$. The BICs of the pairs therefore lie on curves in the plane of hole size and thickness, element \Rl. For sound the pressure emitted straight up or down does not change under a quarter turn, whereas the partners of a pair do. The pressure therefore cannot couple to a pair, $m=0$, and the same pairs are protected, element Rp. The table also unfolds into four blocks set by where the radiation goes, namely compact bodies, resonators with leads, periodic structures, and resonators modulated in time (Supplementary Fig.~1).

\begin{figure}[H]
\centering
\includegraphics[width=\textwidth,height=0.62\textheight,keepaspectratio]{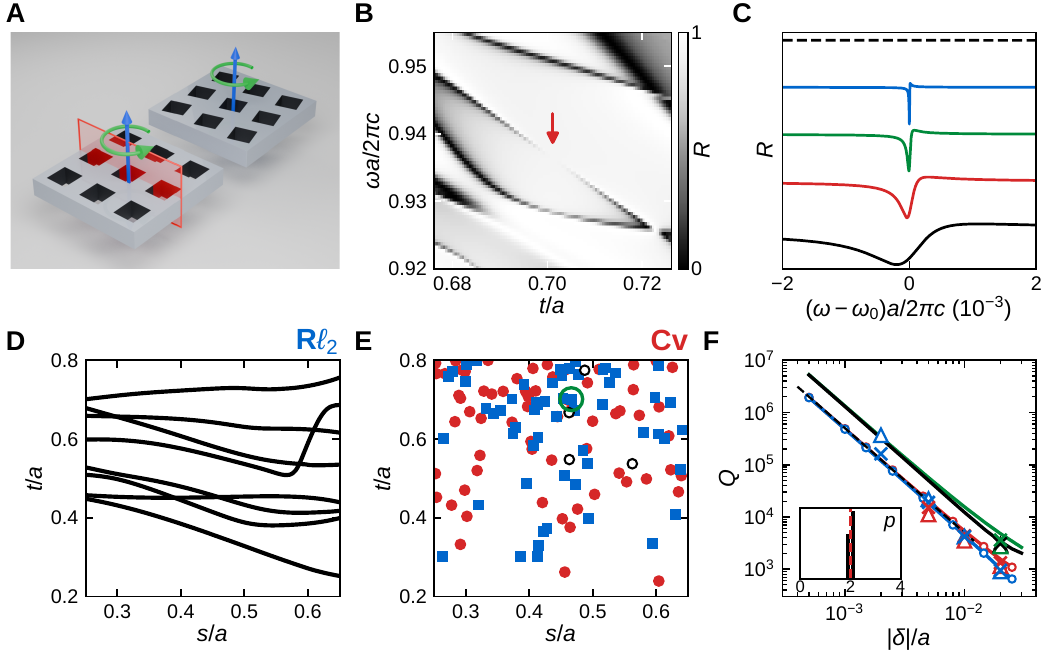}
\caption{\textbf{Isolated trapped states of degenerate pairs in a slab without vertical mirror planes (element Cv).} \pnl{a} Slab with a square lattice of square holes, aligned (front, with a mirror plane in red) and rotated by $15^\circ$ (back), with the fourfold axis in blue. \pnl{b} Normal-incidence reflectance $|r_{xx}|^2$ against thickness $t$ and frequency for rotated holes of size $s=0.466a$, with $a$ the period. The line vanishes at the bound state in the continuum (BIC) at $t=t_0$ (arrow). \pnl{c} Spectra at $\delta=t-t_0$ of $-0.020a$, $-0.010a$, $-0.005a$, and $-0.002a$ (bottom to top) and at the BIC (dashed), offset, with $\omega_0$ at resonance. \pnl{d} With aligned holes, zeros of the width below the diffraction threshold form curves (element \Rl$_2$, the subscript counting degenerate modes), the eight longest of 188 from the guided-mode expansion. \pnl{e} With rotated holes the Fourier-modal method finds isolated zeros of charge $+1$ (red circles) and $-1$ (blue squares), open if undetermined. The green circle marks the BIC of \textbf{b} and \textbf{c}. \pnl{f} Quality factor against the distance from this BIC along $t$ (red for $\delta>0$, blue for $\delta<0$) and $s$ (green, black), from eigenvalues (lines), fitted spectra (circles), the commercial finite-element solver (open triangles), and our code with 1009 plane waves (crosses) at the same slabs. The dashed line shows $Q\propto\delta^{-2}$. The inset gives the growth exponents $p$, $\gamma\propto\delta^p$, at the zeros of \textbf{e}.}
\end{figure}

\needspace{6\baselineskip}\section{Known trapped waves fill two elements}

Every BIC observed in the experiments we examined belongs to Rp or \Rl{} (Supplementary Table~3). Rp holds the BICs protected by symmetry, in photonic crystal slabs\citep{Fan2002,Lee2012}, ducts and water channels\citep{Parker1966,Evans1994}, and degenerate pairs\citep{Tang2021}. \Rl{} holds BICs tuned by one condition, in slabs at isolated angles of incidence\citep{Hsu2013} and in two resonances coupled to one waveguide\citep{Friedrich1985}. The quasi-BICs of lasers and sensors are protected modes made slightly leaky by a small asymmetry of the unit cell, the repeating unit of the pattern\citep{Koshelev2018,Tittl2018}. The measured polarization vortices\citep{Doeleman2018,Jin2019} sit at normal incidence (Rp) or on a mirror plane (\Rl). Calculations have reached Rv in slabs and gratings\citep{Zhen2014,Kang2021,Bykov2024}, single modes of Cv and Cq in gratings\citep{Yuan2021,Abdrabou2023,Bykov2024}, Rm in a model of point dipoles\citep{Ndangali2010}, and Cp in magnetized slabs whose unit cells have no vertical mirror\citep{ZhaoXC2025}. We know of no example of Rq, Qp, or Qq for classical waves.

\needspace{6\baselineskip}\section{Pairs trapped at isolated points}

We count an element as found when its BICs form a set of the dimension that equation~(1) gives and its isolated BICs are generic. The BICs reported below come from the Fourier-modal method, which solves the equations of light layer by layer in a basis of plane waves. Each was checked with a method that represents the field differently (Methods and Supplementary Table~2). One is the guided-mode expansion, which builds the modes from those of a uniform slab without holes. Another is the finite-element method, which solves the equations on a mesh of small cells. In every case tested, a change that removes a BIC by equation~(1), such as adding a substrate, a supporting layer below the slab, did remove it (Supplementary Section~3).

The simplest structure for Cv is the slab of Fig.~3a with its holes rotated with respect to the lattice. The rotation removes the vertical mirror planes and keeps the fourfold axis, the symmetry under a quarter turn. The two partners of each degenerate pair then couple to opposite circular polarizations of the emitted light. Time reversal maps one partner onto the other, so the two stay degenerate, but their couplings become complex. With $m=1$ and $\beta=2$, $c=2$. In the plane of hole size $s$ and slab thickness $t$ the BICs of a pair are therefore isolated points with charge $\pm1$, where both partners are dark at once. We computed a slab with holes rotated by $15^\circ$ and permittivity 12, close to that of silicon. The permittivity is the square of the refractive index, the factor by which a material slows light. Near one of its BICs, the reflectance, the fraction of incident power that the slab reflects, shows the resonance of the pair as a line. This line thins as the thickness approaches the BIC and disappears there (Fig.~3b,c).

With aligned holes the zeros of the width, here computed with the guided-mode expansion, form curves, as element \Rl{} requires (Fig.~3d). With rotated holes, a search seeded by a map of all resonances of 425 slabs found 128 isolated zeros of the radiated amplitude below the diffraction threshold. It found no curves (Fig.~3e). At the 126 zeros where the growth could be followed on one band, the width grows as the square of the distance in every direction tested (Fig.~3f, inset). Its growth exponents lie between 1.87 and 2.1. At the 124 zeros where the charge could be followed it is $\pm1$. The guided-mode expansion also finds only isolated zeros in the same range, 134 of them (Supplementary Fig.~2). At the BIC of Fig.~3b,c the quality factor grows as $\delta^{-2}$ with the distance $\delta$ along both $t$ and $s$ (Fig.~3f). It exceeds $10^6$ within $5\times10^{-4}a$ of the zero, where $a$ is the period of the lattice. The commercial finite-element program CST Studio Suite, on a mesh without the fourfold axis, finds the same resonance at nine slabs around this zero, 0.07\% to 0.14\% higher in frequency. Its quality factors grow toward a zero about $0.002a$ from ours (Fig.~3f).

\needspace{6\baselineskip}\section{Trapped Kramers pairs of light}

The quaternionic row needs an operation that keeps the wave vector, the direction and spatial frequency of the wave, and reverses the sign of a mode when applied twice. For light, time reversal applied twice returns the wave unchanged, so time reversal alone cannot do this, but time reversal combined with a glide can. A glide is a reflection followed by a shift of half a period. Applied twice, the combined operation gives a shift by a full period. This shift multiplies the mode by $-1$ when the wave changes sign from one cell to the next, so that its wave number along the shift is $\pi/a$. On this line of wave vectors every resonance of a film with a glide plane (Fig.~4a) is a Kramers pair. The bands of crystals with operations of this kind pair in the same way\citep{Herring1937,WuHu2015}. Our Fourier-modal code keeps the glide exactly, every resonance it computes is double (Supplementary Fig.~3), and an independent code, Inkstone, reproduces the pairing. A plane wave sent onto the film excites each Kramers pair as a single reflection line. Near the BIC described below, this line narrows as the component $k_y$ of the wave vector normal to the glide plane approaches the BIC and vanishes there (Fig.~4b,c).

\begin{figure}[H]
\centering
\includegraphics[width=\textwidth,height=0.62\textheight,keepaspectratio]{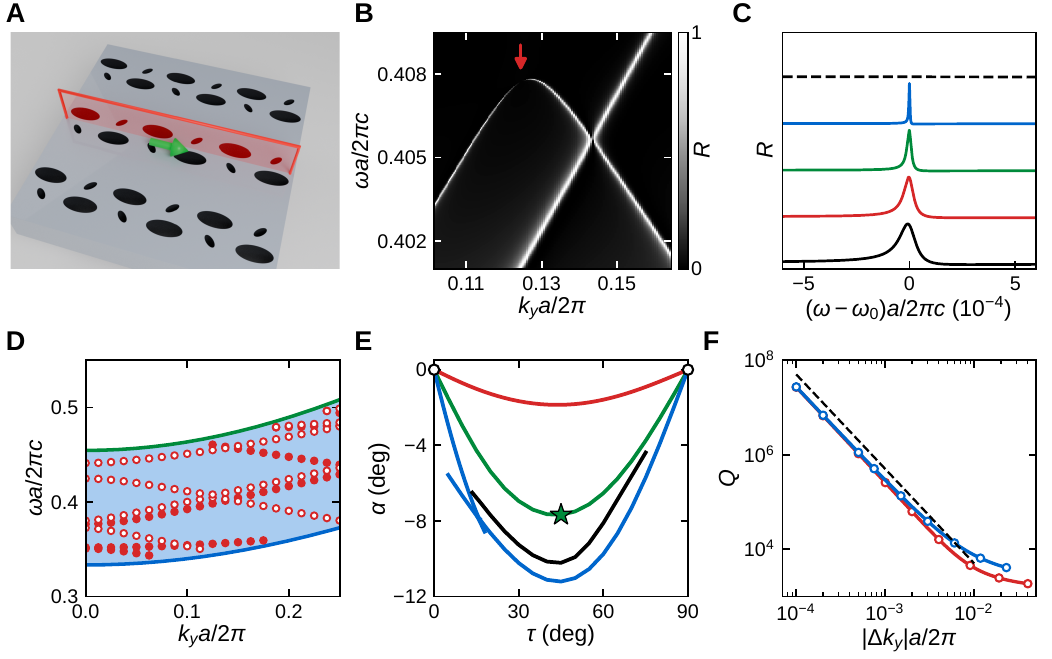}
\caption{\textbf{Trapped Kramers pairs of light in a film with a glide plane (element Qq).} \pnl{a} Film with two large and two small elliptical holes per cell, related by a glide, a reflection in the red plane followed by a half-period shift along the green arrow. The birefringent claddings are not shown. \pnl{b} Reflectance of the ordinary wave incident in the order $(0,0)$ against $k_y$ and frequency at $k_x=\pi/a$, near the bound state in the continuum (BIC) starred in \textbf{e}. The line vanishes at the BIC at $k_y=k_{y0}$ (arrow). \pnl{c} Spectra at $\Delta k_y=k_y-k_{y0}$ of $-0.020$, $-0.010$, $-0.005$, and $-0.002$ in units of $2\pi/a$ (bottom to top) and at the BIC (dashed). \pnl{d} Kramers pairs of resonances, filled if even and open if odd under the up-down mirror, between the thresholds of the ordinary (blue) and extraordinary (green) waves. \pnl{e} Curves of BICs, as the tilt $\alpha$ of the large holes against the tilt $\tau$ of the small ones, for 78 (red), 250 (green), and 346 (blue) plane waves with the inverse rule for the Fourier coefficients and for 250 with Laurent's rule (black, Supplementary Fig.~3). Open circles mark mirror-symmetric films. \pnl{f} Quality factor against $|\Delta k_y|$ for $\Delta k_y>0$ (red) and $\Delta k_y<0$ (blue), from eigenvalues (lines) and fitted spectra (circles). The dashed line shows $Q\propto\Delta k_y^{-2}$.}
\end{figure}

The two polarizations of light would double the channels, so we placed the film between birefringent claddings, layers whose refractive index depends on the polarization. Such claddings separate the diffraction thresholds of the two polarizations, the ordinary and extraordinary waves, and between them only the ordinary waves of two diffraction orders propagate (Fig.~4d). The glide combined with time reversal exchanges these two waves. For modes even, and separately for modes odd, under the up-down mirror they form one Kramers pair of channels, so $m=1$, $\beta=4$, and $c=4$. Any such cladding opens this window. It is 36\% wide in frequency for our model claddings and 11\% for calcite, a common transparent crystal, at a wavelength of 1.55~$\mu$m (Supplementary Section~3). As $c=4$ requires, no resonance of the film becomes dark in a plane of two parameters.

The count also shows how to reach the BIC. With holes that are not tilted the film keeps a second mirror. This mirror splits each Kramers pair into two sectors with one channel each, so $c=2$ and BICs are points of a plane. We add two smaller holes to each cell. Three parameters break this mirror, the tilt $\alpha$ of the large holes and the shift $\delta x$ and tilt $\tau$ of the small ones. They turn such a point into a curve of BICs in five parameters, the other two being the offset $d$ of the holes and $k_y$. At every computed point of the curve both partners of the Kramers pair are dark (Fig.~4e). We represent the permittivity in this basis by the inverse rule, one of two common choices. The pair is then dark for bases of 78 to 346 plane waves at five tilts $\tau$, and up to 526 at $\tau=45^\circ$. The other, Laurent's rule, finds the curve at $\tau=60^\circ$ and $75^\circ$. Inkstone, with the same 78 plane waves, finds the BIC at all 22 points tested. At the film without tilts, where the curve starts, finite elements resolve widths down to $10^{-7}$ of the frequency. They place the BIC within $0.003a$ in $d$ and $0.0012\cdot2\pi/a$ in $k_y$ of the Fourier-modal one. At fixed $\tau$ the BIC is an isolated point of the other four parameters. Around it the width grows as the square of the distance, and the map of the four coupling components has degree $\pm1$, as at a generic point. Every basis gives curves of the same dimension and degree, whereas the position of a curve in the tilt $\alpha$ depends on the basis (Supplementary Fig.~3). Near the BIC of Fig.~4b,c, at $\tau=45^\circ$ with 250 plane waves, the quality factor of the reflection line grows as $\Delta k_y^{-2}$ with the detuning $\Delta k_y$ from the BIC. It reaches $2.7\times10^7$ at $|\Delta k_y|=10^{-4}\cdot2\pi/a$ (Fig.~4f).

\needspace{6\baselineskip}\section{Closed curves of trapped pairs}

A substrate removes the up-down mirror, so each partner of a degenerate pair radiates both upward and downward. For a slab whose holes break the vertical mirror planes and keep the fourfold axis, $m=2$, $\beta=2$, and $c=4$. A BIC then needs four tuned parameters, two more than the hole size and thickness provide. Single modes of gratings reach this element too\citep{Yuan2021,Abdrabou2023}, and here both partners of a pair become dark together. With the mirror planes kept, the couplings are real, $c=2$, and BICs are points of the plane of hole size and thickness. We add four smaller holes to each cell (Fig.~5a). Breaking the mirrors raises $c$ to 4 and adds three parameters, the rotation $\theta$ of the square holes and the position $\psi$ and tilt $\tau$ of the small ones. The point then becomes a closed curve of BICs in five parameters.

\begin{figure}[H]
\centering
\includegraphics[width=\textwidth,height=0.62\textheight,keepaspectratio]{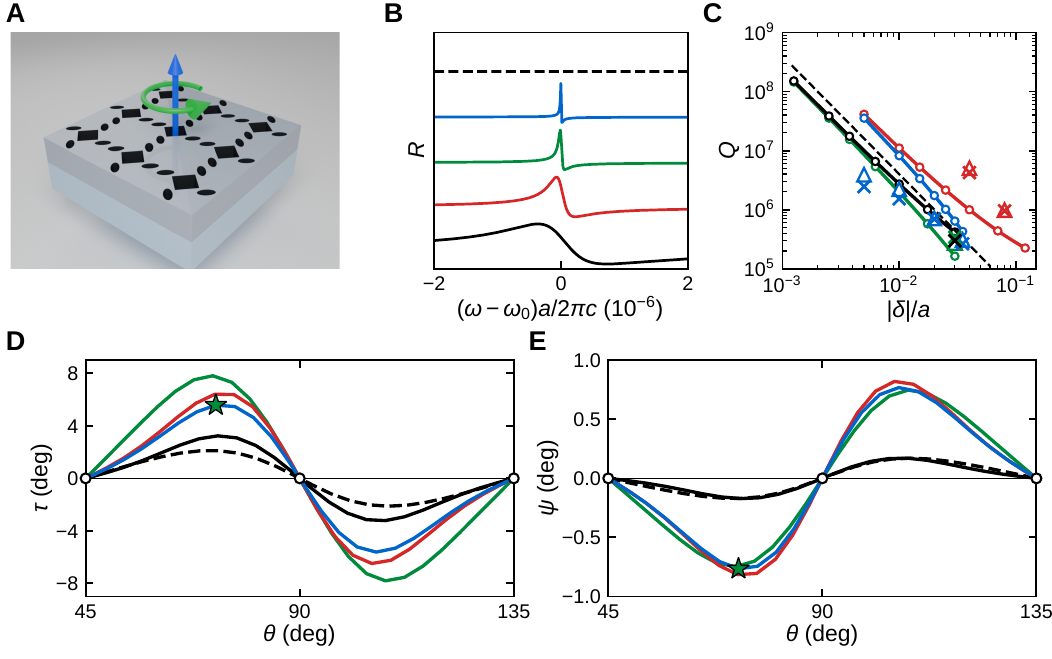}
\caption{\textbf{Closed curves of trapped degenerate pairs in a slab on a substrate (element Cq).} \pnl{a} Slab with permittivity 13 on a substrate with permittivity 2.1, with square holes and four small elliptical holes in each cell. The blue axis and the green arrow mark the fourfold rotation, the only symmetry of the slab away from the mirror-symmetric structures. \pnl{b} Reflectance $|r_{xx}|^2$ of a normally incident wave across the resonance, at thickness offsets $\delta$ of $-0.035a$, $-0.020a$, $-0.010a$, and $-0.005a$ (bottom to top) from the bound state in the continuum (BIC) starred in \textbf{d} and \textbf{e}, and at the BIC (dashed). \pnl{c} Quality factor against the distance from this BIC along $t$ (red for $\delta>0$, blue for $\delta<0$) and along $s$ (green and black), from eigenvalues (lines), fitted spectra (circles), the commercial finite-element solver (open triangles), and our code with 901 plane waves (crosses) at the same slabs. The dashed line shows $Q\propto\delta^{-2}$. \pnl{d} Closed curves of BICs from the Fourier-modal method at five sizes of the basis, drawn as the tilt $\tau$ of the small holes against the rotation $\theta$ of the square holes, for 113 (black), 149 (dashed), 197 (green), 253 (red), and 317 (blue) plane waves. Open circles mark mirror-symmetric slabs. \pnl{e} Position $\psi$ of the small holes along the same curves.}
\end{figure}

Near a point of this curve, computed with 317 plane waves, the reflection shows a Fano line, the asymmetric shape of a narrow resonance on a smooth background. The line narrows as the thickness approaches the BIC and vanishes there (Fig.~5b). The quality factor grows as $\delta^{-2}$ along both the thickness and the hole size, to $1.5\times10^8$ at $0.00125a$ from the BIC (Fig.~5c). The commercial finite-element program finds the resonance at eight slabs around this point, with quality factors from $2.7\times10^5$ to $5.0\times10^6$ that grow toward a BIC at a thickness $0.017a$ larger. With 901 plane waves our code also moves its BIC to a thickness $0.018a$ larger than with 317, close to the finite-element BIC. The quality factors of the two programs then agree within a factor of 1.6 (Fig.~5c). At each of five bases of the Fourier-modal method, from 113 to 317 plane waves, the curve closes with the coupling below $10^{-9}$ at every point. It winds once around the rotation angle $\theta$ (Fig.~5d,e). The guided-mode expansion also finds a closed curve of BICs of the same element (Supplementary Fig.~4).

The remaining elements follow in the same way. The aligned slab of Fig.~3a above its diffraction threshold gives Rm, with isolated BICs in hole size, thickness, and permittivity (Supplementary Fig.~5). A slab with rotated holes on glass at a general angle of incidence gives Rq, with isolated BICs in four parameters (Supplementary Fig.~6). Protected pairs of Cp appear in a hexagonal lattice of rotated holes (Supplementary Section~3). For sound they appear in the slab with rotated holes below its diffraction threshold (Supplementary Fig.~7). BICs of Rv appear in a resonator whose frequency is modulated in time with three tones, described in Supplementary Section~3 with the isotopes.

\needspace{6\baselineskip}\section{A protected Kramers pair in a cavity}

Qp needs a Kramers pair with no open channel. We checked all 80 symmetry groups of patterned films that keep time reversal, as films without magnetization do. In all of them Kramers pairs occur only where every open channel couples to them, so such films have no Qp (Supplementary Sections~3 and 4). A resonator with leads gives Qp for light more simply, because its channels, the waves guided by the leads, can all lie outside the sector of the pair. It then needs an operation that combines time reversal with a rotation and reverses the sign of the wave when applied twice. A quarter turn followed by time reversal, applied twice, gives a half turn. On modes that change sign under the half turn the combined operation therefore squares to $-1$, and every such mode is a Kramers pair. Time reversal also reverses magnetization, so a magnetized structure keeps this symmetry when a quarter turn carries posts magnetized up onto posts magnetized down. The same operation protects the states at the hinges of a class of higher-order topological insulators\citep{Schindler2018}.

\begin{figure}[H]
\centering
\includegraphics[width=0.96\textwidth,height=0.62\textheight,keepaspectratio]{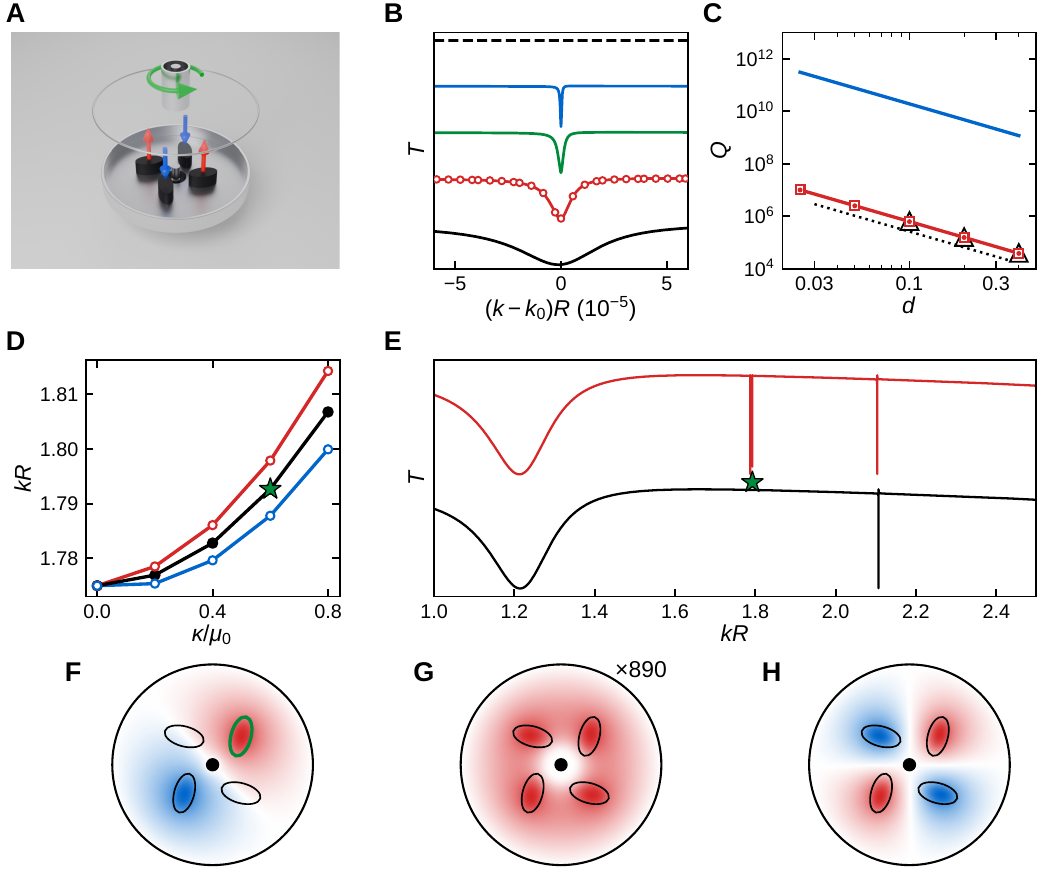}
\caption{\textbf{A protected Kramers pair in a microwave cavity (element Qp).} \pnl{a} Metal cavity with four ferrite posts magnetized up (red) and down (blue) in turn, fed by two coaxial lines. \pnl{b} Transmission near the radiating member with the permittivity of one post changed by $d=0.4$, 0.2, 0.1, and 0.05 (bottom to top) and equal posts (dashed), normalized and offset (resonant wave number $k_0$, cavity radius $R$). Circles repeat $d=0.2$ on an unstructured mesh. \pnl{c} Quality factors of the radiating (red) and near-dark (blue) members, from eigenvalues (lines) and transmission poles (dots) on a symmetric mesh, eigenvalues on the unstructured mesh (squares), and transmission poles from a commercial solver (CST Studio Suite, triangles), with $Q\propto d^{-2}$ (dotted). \pnl{d} Frequencies of the modes odd under the half turn against the off-diagonal permeability $\kappa$. Alternating magnetization keeps the pair degenerate (black), and uniform magnetization splits it into two dark modes of element Cp (red, blue). \pnl{e} Transmission $|t|^2/(|t|^2+|r|^2)$. Equal posts (black) show only modes even under the half turn, and a changed post (red, $d=0.2$, offset) reveals the pair (star). \textbf{f}--\textbf{h}, Real part of the axial electric field $E_z$ in the midplane, cavity driven along one line, from CST (red and blue, opposite signs), at the frequency of the line of the radiating member for $d=0.2$, with the changed post in green (\textbf{f}); the same frequency with equal posts, magnified 890 times, where only a field even under the half turn remains (\textbf{g}); a mode even under the half turn, at 4.96~GHz for $R=2$~cm (\textbf{h}).}
\end{figure}

We placed four posts of ferrite, a magnetic ceramic, magnetized up and down in turn, in a metal cylinder (Fig.~6a). Two coaxial lines, cables with a central wire inside a metal tube, feed the cylinder along its axis. The posts are elliptical and turned away from the radial direction, which removes the vertical mirror planes, and the alternating magnetization removes the quarter turn alone. Up to $kR\approx9.7$, with $k$ the wave number and $R$ the radius of the cavity, the only open channels are the fundamental waves of the two lines. These waves do not change under the half turn. Modes odd under the half turn therefore have $m=0$ and $\beta=4$, so $c=0$, and should form degenerate pairs that do not radiate at any value of the parameters.

We computed the cavity with two finite-element codes (Methods), one on a mesh with the exact fourfold symmetry and one on an unstructured mesh without it. Between $kR=1$ and 2.5 the symmetric mesh gives one pair of modes odd under the half turn, at $kR=1.793$. The pair is degenerate to $10^{-12}$, and its decay rate is zero to the precision of the arithmetic. The modes even under the half turn radiate into the lines, with $Q=6.7$ and $6.7\times10^4$. On the unstructured mesh the pair lies 0.6\% lower, a difference that falls to 0.13\% as the symmetric mesh is refined. A wave sent along one line passes the cavity without any trace of the pair, and its transmission departs from a smooth background by less than $10^{-12}$ (Fig.~6b). Changing the permittivity of one post by $d$ breaks both the half turn and the combined symmetry. The pair then splits into two members that radiate with widths proportional to $d^2$ (Fig.~6c). The transmission then drops nearly to zero at the frequency of one member. The width of the other member is $3\times10^4$ times smaller. Magnetizing all posts in one direction breaks the combined symmetry and splits the pair by up to 0.8\% of its frequency. Alternating magnetization, in contrast, keeps it degenerate at every magnetization tested (Fig.~6d). The two modes into which uniform magnetization splits the pair stay dark, because the half turn alone still forbids their radiation. They become two BICs of Cp. Over a wide band, equal posts show only the modes even under the half turn, and a changed post reveals the pair (Fig.~6e).

Absorption breaks time reversal, but the pairing survives through reciprocity. The permeability of the ferrite, the magnetic counterpart of the permittivity, is a matrix, and exchanging its rows and columns reverses the magnetization. The quarter turn combined with this exchange turns the absorbing cavity into the same cavity with source and detector exchanged. This keeps every mode odd under the half turn double (Supplementary Section~3). With the absorption of the copper walls, the ferrite, and the dielectric included, the pair stays degenerate to $10^{-13}$ of its frequency. Its quality factor is then 970 for a polycrystalline garnet ferrite (Supplementary Fig.~8). Two weak sources inside the absorbing cavity see the pair as one resonance whose response has rank two, as two independent fields require (Supplementary Fig.~9). When all posts are magnetized up, they see two resonances of rank one. The commercial program uses a mesh without the symmetry and a permeability of the ferrite that varies with frequency. It gives the radiating member quality factors 3\% higher, proportional to $d^{-2.01}$ (Fig.~6c). With equal posts it shows no line, and its fields put the radiating member on the diagonal through the changed post (Fig.~6f--h).

\needspace{6\baselineskip}\section{Discussion}

The element of a BIC determines how it responds to imperfections. A protected BIC survives any change that keeps the symmetry. A BIC on a curve moves along the curve, so retuning one parameter, such as the angle of incidence, brings it back. A point BIC with charge $\pm1$ moves in its plane and disappears only by meeting a partner of opposite charge\citep{Jin2019,Kang2021}. For quasi-BIC sensors that detect molecules, the table therefore names the symmetry that keeps the operating mode within reach of a single adjustment.

Each element can be tested by mapping the quality factor over the parameters that the table names. A set of BICs of higher dimension than $D-c$, in a family with no symmetry beyond the one counted, would disprove the count. In slabs with rotated square holes the quality factor of a degenerate pair should grow without bound only at isolated points of the plane of hole size and thickness. For a quality factor above $10^4$, set by radiation alone, these two have to stay within 1.8 to 15~nm at a period of 500~nm. At 1~cm the allowed range grows to 35 to 300~$\mu$m (Supplementary Section~3). In a glide film between birefringent claddings every resonance should be double where the wave changes sign from cell to cell. It should become dark only when four parameters are tuned together. The ferrite cavity should show no transmission line from the pair until one post is changed. The depth of the line then grows as the square of the change, to 10\% for a change of 0.4 in the permittivity of one post (Supplementary Fig.~8).

Three integers set by symmetry and by the frequency window sort BICs into a periodic table. Its rows give the class of the couplings, and its columns give the number of conditions, which fixes the dimension of each set of BICs. The observed BICs we examined occupy two of its elements, and earlier calculations reached five more. The table predicted a structure for each of the eight elements without an experimental example, including the three with no earlier example. Calculations, full-wave for seven of them and checked by a second, independent calculation for all eight, found the BICs of each where the table placed them. They include BICs of light formed by Kramers pairs in a glide film and, in a magnetized resonator with leads, the protected Kramers pair that films without magnetization cannot host. The count needs only the symmetry and the open channels, so it applies equally to light, sound, vibrations of solids, and water waves. For a chosen kind of BIC, the table gives the symmetry, the frequency window, and the number of parameters to tune. It also tells whether the BICs fill a family, lie on curves, or sit at isolated points.

\end{doublespace}

\begin{singlespace}
\IfFileExists{refs_main.tex}{\renewcommand{\refname}{References}

}{}
\end{singlespace}

\clearpage
\begin{doublespace}
\section*{Methods}\makeatletter\immediate\write\@auxout{\string\citation{METHODSSTART}}\makeatother
\mhead{Counting the conditions}
\emph{Couplings.} In temporal coupled-mode theory a mode couples to channel $j$ with an amplitude $d_j$, and with channels normalized to unit power its decay rate is $\gamma=\tfrac12\sum_j|d_j|^2$ \citep{Fan2003,Suh2004}. A BIC has $\mathbf{d}=0$.

\emph{Sectors and $m$.} Let $G$ contain the operations $g=\{R_g|\boldsymbol{\tau}_g\}$, a rotation or reflection $R_g$ followed by a translation $\boldsymbol{\tau}_g$ (nonzero for glides and screws), that leave the structure invariant and map the Bloch wave vector $\mathbf{k}$ to itself up to a reciprocal vector. A mode of the irreducible representation $\alpha$ couples only to channel combinations of the same $\alpha$, and the number of independent couplings is the multiplicity \citep{Serre1977}
\begin{equation}
m_\alpha=\frac{1}{|G|}\sum_{g\in G}\chi_{\mathrm{ch}}(g)\,\chi_\alpha(g)^{*},\qquad
\chi_{\mathrm{ch}}(g)=\sum_{\mathbf{G}:\,R_g(\mathbf{k}+\mathbf{G})=\mathbf{k}+\mathbf{G}}e^{-i(\mathbf{k}+\mathbf{G})\cdot\boldsymbol{\tau}_g}\,\chi_{\mathrm{pol}}(g),
\end{equation}
where the sum runs over the open orders that $R_g$ leaves in place and $\chi_{\mathrm{pol}}(g)$ is the trace of $R_g$ on the polarizations of one order. The wave enters only through $\chi_{\mathrm{pol}}$. At normal incidence light carries an in-plane vector, sound carries a scalar pressure, and an elastic solid carries three displacements. A sector with $m_\alpha=0$ is protected while the set of open channels stays the same.

\emph{Antiunitary operations and $\beta$.} When an antiunitary operation $A$, time reversal $T$ or its product with a spatial operation, maps $\mathbf{k}$ to itself, Herring's test gives the class \citep{Herring1937,Bradley1972}:
\begin{equation}
\frac{1}{|G|}\sum_{g\in G}\chi_\alpha\big((Ag)^2\big)=+1,\ 0,\ -1\quad\text{for}\quad\beta=1,\ 2,\ 4.
\end{equation}
In a real sector the mode can be chosen invariant under $A$, and in a channel basis fixed by the background scattering matrix its couplings are real up to a common phase. A complex sector has no such $A$, or $A$ maps $\alpha$ onto another sector of the same frequency, as $T$ exchanges the partners $E_\pm$ in a structure with a fourfold axis and no vertical mirrors. In a quaternionic sector $A^2=-1$, so every mode has a degenerate partner $A\psi$, the channels pair up, and the couplings of a mode pair to a channel pair form a quaternion with four real components. With $m=m_\alpha$ for $\beta=1$ and 2, and $m=m_\alpha/2$ Kramers pairs of channels for $\beta=4$, a BIC needs $\beta m$ real conditions. An antiunitary operation ties the couplings of a mode to their complex conjugates through the background scattering matrix of the channels \citep{Fan2003}. When the operation keeps each side of a film, as the half turn about the normal combined with time reversal, $C_{2z}T$, or a vertical mirror combined with time reversal does, this relation links the couplings on the two sides through the direct transmission of the background. Where the block of this transmission between the channels of the two sides is invertible, a zero toward one side then forces a zero toward the other. With one channel on each side, as in the mirror-symmetric slabs on a substrate (element Rv), a nonzero transmission suffices. The count $c$ does not depend on the value of this transmission.

\emph{Degeneracy and $r$.} If a mode of the closed structure is $n$-fold degenerate within one sector and the channels lift the degeneracy, the free choice of the combination removes $r=\beta(n-1)$ conditions, so that equation~(1) becomes
\begin{equation}
c=\beta\,(m-n+1)\quad\text{for}\quad n\le m,\qquad c=0\quad\text{for}\quad n>m.
\end{equation}
Here the dark combinations are the vectors $\mathbf{x}$ with $W^{\mathrm{T}}\mathbf{x}=0$ for the $n\times m$ matrix $W$ of couplings of the degenerate modes, and the $n\times m$ matrices over the real numbers, the complex numbers, or the quaternions whose rank is below $n$ form a set of real codimension $\beta(m-n+1)$. Two assumptions are needed. First, with the channels attached, the degenerate block of the effective Hamiltonian is $\omega_0+\Delta-\tfrac{i}{2}W^{*}W^{\mathrm{T}}$, where $W$ holds the couplings of the degenerate modes to the channels and $\Delta$ is their Hermitian splitting, and a combination with $W^{\mathrm{T}}\mathbf{x}=0$ has a real frequency only if it is also an eigenvector of the Hermitian splitting. The combination is such an eigenvector without tuning when $\Delta$ is proportional to the identity, when $\Delta=W^{*}KW^{\mathrm{T}}$ acts through the couplings, or when a symmetry kept by the channels fixes $\mathbf{x}$. For a degeneracy forced by a symmetry that the channels keep, Schur's lemma makes $\Delta$ proportional to the identity on the degenerate modes, so $r$ follows from the symmetry alone. For an accidental degeneracy the reactive part of the coupling to the channels, the shift of the frequencies that the open channels cause, generally mixes the dark and bright combinations, and the condition on $\Delta$ has to be checked in the open structure. Second, the degeneracy has to persist at all parameters varied. When $r\ge\beta m$, that is, when the degeneracy $n$ exceeds $m$, a dark combination exists without tuning and $c=0$. An accidental degeneracy costs $\beta+1=2$, 3, or 5 conditions \citep{vonNeumann1929b}, and $D$ is then the dimension of the set on which it persists. In a ring with two leads the two senses of propagation are degenerate at every geometry, and the mirror symmetry of each junction makes a standing wave that is odd about both lead axes an eigenmode, so $m=2$, $r=1$, and $c=1$. At a degeneracy of the Hermitian part of two bands in a real sector with one channel, $n=2$ and $m=1$, so $c=0$ and the dark combination is a BIC. In the guided-mode expansion, which adds radiation to the bands of the closed slab, every degeneracy point of two bands is such a point.

\emph{Dimension and charge.} The $D$ parameters are structural parameters and the varied components of $\mathbf{k}$, while the frequency is fixed by the eigenvalue problem. For generic families, $c$ conditions cut out a set of dimension $D-c$. When $c=2$ the conditions form one complex function $a_1+ia_2$, and an isolated zero carries the charge \citep{Zhen2014,LuZhou2026}
\begin{equation}
q=\frac{1}{2\pi}\oint d\arg\,(a_1+ia_2),
\end{equation}
with $q=\pm1$ for a generic zero, around which the width grows as the square of the distance. The total charge inside a loop is fixed by the winding along it, so charged BICs appear or disappear in pairs of opposite charge \citep{Jin2019,Kang2021}, and a degeneracy point (DP) of two bands inside the loop adds $\pm1/2$, because the phase of a real eigenvector turns by $\pi$ around it. Where such BICs merge, and at zeros of higher order, the Jacobian of the conditions, the matrix of their derivatives with respect to the parameters, loses rank, so these cases need tuning beyond the count. For $c>2$ the charge becomes the degree of the map from $c$ parameters to the $c$ conditions, which at a generic zero is the sign of the determinant of their Jacobian. For $c=3$ the real coupling vector then covers a small sphere around the zero once, and for $c=4$ the four real components cover a small three-sphere in the same way.

\mhead{Structures and units}
Frequencies are given as $f=\omega a/2\pi c$, with $a$ the period and $c$ here the speed of the wave outside the structure, not the number of conditions. Widths are given as $\gw$ for the complex frequency $\omega-i\gamma$. Unless stated otherwise, slabs have permittivity 12 and air holes and are surrounded by air. For sound the squared refractive index is 12 and the density uniform. Square lattices have square holes of side $s$, rotated by $\theta$ with respect to the lattice, in a slab of thickness $t$. Scans with the guided-mode expansion used a $61\times61$ grid with $0.25a\le s\le0.65a$ and $0.2a\le t\le0.8a$. For the cavity of Fig.~6, frequencies are given as $kR$, with $k$ the wave number in vacuum and $R$ the radius of the cavity.

\mhead{Numerical methods}
Every element was checked by a second calculation: a method that represents the field or the radiation differently, an independent code of the same method, a second wave and structure for the protected pairs of Cp, or the limit of weak coupling for the modulated resonator of Rv (Supplementary Table~2). Slabs for light were computed with the guided-mode expansion (GME) of legume 1.0.3 \citep{Minkov2020}, which expands the field in the guided modes of the uniform slab and obtains each width from the overlap of the mode with the open diffraction orders \citep{Andreani2006}. We kept reciprocal vectors with $|\mathbf{G}|\le5\cdot2\pi/a$ ($4.5\cdot2\pi/a$ for hexagonal lattices) and six guided modes for each parity under the midplane mirror $\sigma_z$. The symmetry sector of a mode follows from the characters of its eigenvector.

Slabs were also computed with the Fourier-modal method \citep{Moharam1981,Li1996,Tikhodeev2002}, which expands the field in plane waves in each layer, keeps the coupling to the open orders exact within this basis, and finds widths from poles of the scattering matrix at complex frequency. We used Inkstone 0.3.15 \citep{Inkstone} with 49 to 289 plane waves and, for Cv, Cq, Rm, and Rq, our own code with exact Fourier coefficients, Laurent's rule for the in-plane fields, and the inverse rule for the field component $E_z$ normal to the slab \citep{Li1996}. For Cv, Cq, and Rm our code works in the sector in which the fourfold rotation has eigenvalue $+i$. It used $|\mathbf{G}|\le8\cdot2\pi/a$ and $10\cdot2\pi/a$ (197 and 317 plane waves) for Cv and Rm, 1009 and 901 plane waves at the slabs of the finite-element checks of Cv and Cq, $|\mathbf{G}|\le5$ to $7\cdot2\pi/a$ for Rq, and $|\mathbf{G}|\le6$ to $10\cdot2\pi/a$ (113 to 317 plane waves) for Cq. For Cv and Rm its searches started from its own map of resonances, all poles on a grid of the parameters, without input from the GME. Positions quoted from Inkstone come from its exact routine for rotated rectangles.

For Qq we wrote a Fourier-modal code for the admittance matrix with 78 to 526 reciprocal vectors, in sets that keep the glide and its product with time reversal exactly, and checked it with Inkstone run on the same reciprocal vectors. At a doubly degenerate resonance two singular values of the admittance matrix vanish, so the ratio $\sigma_2/\sigma_3$ of the second to the third smallest singular value measures the pairing. For sound we wrote scalar versions of the GME and of the Fourier-modal method. Curves of BICs were followed by continuation in arc length. The ring was computed with finite elements on a mesh and checked on an independent finer one, and the modulated resonator from the recurrence for its Floquet harmonics.

\mhead{Spectra}
The reflection spectra of Figs.~3 to 5 were computed with the Fourier-modal codes that gave the BICs they show, with 317 plane waves for Cv and Cq and 250 for Qq. For a uniform slab these codes reproduce the analytic reflection to $10^{-12}$ or better, and $R+T$ differs from 1 by less than $10^{-12}$. Each spectral line was computed on a uniform grid of frequencies, with points added across each narrow resonance, and fitted by a rational function with the adaptive Antoulas--Anderson (AAA) algorithm \citep{Nakatsukasa2018}. At six frequencies left out of the fit, three of them within a few widths of the resonance, the fit differs from the computed amplitude by at most $10^{-8}$ for Cv, $3\times10^{-7}$ for Qq, and $2\times10^{-5}$ for Cq. Each pixel of the maps in Figs.~3b and 4b is the mean of $R$ over its frequency interval, integrated from the fit on a grid that resolves the narrowest line, so a line narrower than a pixel keeps its spectral weight. The circles in Figs.~3f, 4F, and 5C are the poles of these fits nearest to the resonance. The fits use only the computed amplitudes, and the widths of their poles differ from those of the eigenvalues of the same code by at most $3\times10^{-9}$ of the width for Cv, $3\times10^{-7}$ for Qq, and $4\times10^{-6}$ for Cq.

\mhead{Microwave cavity}
The cavity of Fig.~6 is a metal cylinder of radius $R$ and height $0.2R$. Two coaxial lines with inner and outer radii $0.06R$ and $0.15R$ feed it on its axis through the two end walls, and their inner conductor crosses the cavity. Four elliptical ferrite posts with semi-axes $0.2R$ and $0.1R$ fill its height. They are centered at radius $0.4R$ and angles $45^\circ+90^\circ k$, with their major axes turned by $30^\circ$ from the radial direction. The ferrite has permittivity 15 and the permeability tensor of a ferrite magnetized along the axis \citep{Polder1949}, with diagonal components $2\mu_0$ in the plane and $\mu_0$ along the axis and off-diagonal components $\pm i\kappa$, $\kappa=0.6\mu_0$, whose sign follows the magnetization.

We used two finite-element codes and name each calculation by its mesh. Lowest-order edge elements \citep{Nedelec1980}, assembled with scikit-fem \citep{Gustafsson2020}, discretize the cavity on a tetrahedral mesh built from one quarter of the cavity and its copies rotated by quarter turns. This symmetric mesh has the exact fourfold symmetry, and the problem splits exactly into the sectors even and odd under the half turn. NGSolve, with curved elements of second and third order, discretizes it on an unstructured mesh made by Netgen \citep{Schoberl1997}, which has no fourfold symmetry. For the eigenvalues each coaxial line continues for a length $L_c$ beyond the cavity and ends in a perfectly matched layer, an absorbing layer with the complex stretching $1+3i$ written into the material tensors in both codes. In the driven calculations a port condition, exact for the transverse electromagnetic (TEM) wave, ends each line at the distance $R$ from the cavity, and the transmission $T=|t|^2$ is normalized to the power of the incident TEM wave. The symmetric mesh represents the TEM wave at the ports approximately, so on it $|t|^2+|r|^2$ differs from 1 by 0.2\% to 6\%, varying slowly with frequency. Each trace of Fig.~6b is therefore divided by its value away from the line, and Fig.~6e shows $|t|^2/(|t|^2+|r|^2)$, which equals $T$ for a lossless structure. The dots in Fig.~6c are the poles of rational fits to the computed transmission nearest to the resonance, obtained as for the slabs.

For the computations with absorption, at $R=2$~cm, the walls of the cavity and of the coaxial lines obey the Leontovich condition $\mathbf{E}_t=Z_s\mathbf{H}\times\mathbf{n}$ with the surface impedance $Z_s=(1-i)\omega\mu_0\delta_s/2$ of copper, with conductivity $5.8\times10^7$~S/m and skin depth $\delta_s=5.05\times10^{-5}R$ at the frequency of the pair. The walls of the absorbing layers stay perfectly conducting. The ferrite has the Polder tensor with the damping of a resonance linewidth $\mu_0\Delta H$ of 2~mT, as in polycrystalline garnets, or 0.05~mT, as in single crystals \citep{Polder1949}, fixed at the frequency of the pair, and the permittivity $15(1+2\times10^{-4}i)$. First-order estimates of each loss use the fields of the lossless pair. The driven calculations with absorption used the symmetric mesh, with the port planes at $1.5R$, copper walls, the single-crystal ferrite, and the lossy dielectric.

To drive the pair from inside, we placed two sources in the lossy cavity, with copper walls, the single-crystal ferrite, and the lossy dielectric, on the unstructured mesh with curved elements of second order. Each source is a vertical current of uniform density in a column of air of radius $0.04R$ that spans the height of the cavity, one at radius $0.7R$ and angle $10^\circ$ and one at radius $0.62R$ and angle $120^\circ$, so the sources add no material. The response $G_{ij}$ is the mean of $E_z$ over source $i$ when source $j$ carries unit current. We computed the $2\times2$ matrix $G$ and the transmission $t$ between the lines at 41 equally spaced values of $kR$ within $\pm0.7\%$ of the pair and at 15 more within five widths of each resonance. Rational fits, as for the slabs, gave the poles common to the four elements of $G$, and with the poles fixed, least squares gave the residue of each pole, a $2\times2$ matrix, and a quadratic background. A nondegenerate mode gives a residue of rank one, the product of its fields at the two sources, a degenerate pair with two independent fields gives rank two, and a pair whose two fields have merged into one gives a pole of second order. The ratio $\sigma_2/\sigma_1$ of the two singular values of a residue measures its rank.

We also computed the cavity at $R=2$~cm with the frequency-domain finite-element solver of CST Studio Suite 2025, a commercial code that shares no part with the other two. In it the ferrite has the Polder tensor with its own frequency dependence, for a ferromagnetic resonance at 7.128~GHz and a magnetization frequency $\gamma\mu_0M_s/2\pi$ of 4.562~GHz. These give the diagonal component $2\mu_0$ and $\kappa=0.6\mu_0$ at 4.277~GHz, the frequency of the pair at $kR=1.793$, and $1.993\mu_0$ and $0.593\mu_0$ at the frequency of the pair in this solver, whereas the other two codes keep both fixed. The eigenmode solver of CST does not accept gyrotropic materials, so we computed the transmission between the TEM ports at the ends of the two lines, of length $1.5R$, at 72 equally spaced frequencies from 4.17 to 4.31~GHz, and obtained poles and residues from rational fits as for the slabs. The mesh, refined adaptively at 4.6~GHz, has tetrahedral elements of third order and no fourfold symmetry. Absorption enters through copper walls with conductivity $5.8\times10^7$~S/m, the damping of the single-crystal or polycrystalline ferrite, with the linewidths given above at the frequency of the pair, and the dielectric loss above. The field maps of Fig.~6f--h come from the same mesh solved at single frequencies.

\mhead{Finite-element checks of the slabs}
The slabs of Cv and Cq were also computed with CST Studio Suite. The unit cell has periodic boundaries in the plane and Floquet ports with 18 modes at $2.5a$ (Cv) or $2a$ (Cq) from the slab, and for Cq the substrate extends to the lower port. The tetrahedral mesh, with elements of third order and without the fourfold symmetry, was refined adaptively at the frequency of the Fourier-modal resonance in 4 to 10 passes, until the scattering parameters changed by less than 0.002 in two successive passes, except at two slabs, where the last two changes were 0.0013 to 0.0034. The reflection of a normally incident wave was computed at 25 (Cv) or 17 (Cq) frequencies around the resonance and then, on the same mesh, at 21 to 25 frequencies in narrower windows, until the spacing of the frequencies fell below the half width of the line. The resonance is the pole with the largest residue of an AAA fit to the computed amplitudes.

\mhead{Zeros, curves, points, and charges}
A mode counts as dark when $\gw$ falls below a threshold set by the precision of the method, namely $10^{-12}$ for GME scans of square lattices, $10^{-14}$ for hexagonal lattices, $10^{-16}$ for Rm, $10^{-10}$ for the Fourier-modal method, and $10^{-12}$ and $10^{-16}$ along the curves of Qq and along the guided-mode curve of Cq. The poles of the Fourier-modal code for Cq give widths only down to the round-off level of about $10^{-15}$, so along its curves we required instead a norm $|\mathbf{d}|<10^{-7}$ of the vector of couplings, for which $\gw\approx|\mathbf{d}|^2/300$ in the normalization of our code. A set of zeros counts as a curve when it is at least $0.05a$ long and confirmed along its length, and as a point when the width grows as $\delta^p$ with an exponent $1.8\le p\le2.2$ in every direction tested, with $\delta$ the distance from the zero. The charge is the winding of the phase of the coupling on a circle of radius $10^{-3}$ in the scaled parameters ($s/a$, $t/a$, or $ka/2\pi$) through 16 points. A cell of the grid around which a real eigenvector returns with reversed sign contains a degeneracy point (DP) of two bands.

\mhead{Tests of the count}
For each structure the count fixes in advance the dimension of the set of BICs and the quadratic growth of the width at isolated BICs. A set of another dimension, or a BIC that survives a change that removes it by equation~(1), would contradict the count. These predictions, with the method and its settings, were recorded before each calculation and will be deposited with the scripts and the computed data. Conserved quantities beyond the geometry enter the symmetry group as operators that commute with the wave equation (Supplementary Section~1). One such quantity arises in a resonator modulated with two tones, whose closed harmonics split into two uncoupled blocks of the Floquet equations and so add one condition to the count (Supplementary Section~3). With such quantities included, no calculation contradicted the count. The mesh, the basis, and the search range were refined until the reported quantities stopped changing within the stated tolerances, and each checking method ran with its own settings.

\mhead{Use of large language models}
The author used a large language model (LLM) to edit the final version of the manuscript and to write the Python code and scripts for the calculations. The author checked this work.

\mhead{Data availability}
The computed data that support the findings of this study will be deposited in Zenodo and made public on publication. Until then they are available from the corresponding author.

\mhead{Code availability}
The scripts that produced the data and the figures will be deposited in Zenodo together with the data.

\end{doublespace}

\begin{singlespace}
\IfFileExists{refs_methods.tex}{\renewcommand{\refname}{Methods references}

}{}
\end{singlespace}

\begin{doublespace}
\mhead{Funding}
This work received no financial support.

\mhead{Author contributions}
A.K. conceived the work, derived the count, performed the calculations, and wrote the manuscript.

\mhead{Competing interests}
The author declares no competing interests.

\mhead{Additional information}
Supplementary Information is available for this paper. Correspondence and requests for materials should be addressed to Alex Krasnok.

\end{doublespace}

\end{document}